\pdfoutput=1
\documentclass[pra,twocolumn,superscriptaddress,amsmath,amssymb,floatfix]{revtex4-1}
\usepackage{graphicx,bm,xcolor}
\usepackage[colorlinks=true,citecolor=blue,urlcolor=blue]{hyperref}
\newcommand{\ket}[1]{|#1\rangle}
\newcommand{\bra}[1]{\langle #1|}
\newcommand{\braket}[2]{\langle #1|#2\rangle}
\newcommand{\dw}{\delta\omega}

\newcommand{\GAC}{\Gamma_{Ap}}
\newcommand{\OmA}{\Omega_A}
\newcommand{\OmS}{\Omega_S}
\newcommand{\Dcal}{\mathcal{D}}

\begin{document}

\title{Optical detection of atomic cavity QED in a two-waveguide system}

\author{Jiashu Teng}
\affiliation{Center for Joint Quantum Studies and Department of Physics, School of Science, Tianjin University, Tianjin 300350, China}

\author{Kun-Peng Li}
	\affiliation{Center for Joint Quantum Studies and Department of Physics, School of Science, Tianjin University, Tianjin 300350, China}
	\affiliation{Tianjin Key Laboratory of Low Dimensional Materials Physics and Preparing Technology, Tianjin University, Tianjin 300350, China}

\author{Wei Nie}
\email{weinie@tju.edu.cn}
\affiliation{Center for Joint Quantum Studies and Department of Physics, School of Science, Tianjin University, Tianjin 300350, China}
\affiliation{Tianjin Key Laboratory of Low Dimensional Materials Physics and Preparing Technology, Tianjin University, Tianjin 300350, China}

%\date{\today}

\begin{abstract}
A Fabry-P\'erot cavity can be formed by two atomic mirrors in a waveguide.
However, highly reflecting mirrors make it challenging to observe cavity-atom interaction through the same waveguide.
In this work, we study cavity QED in a two-waveguide system,
in which an auxiliary waveguide directly drives a probe atom
coupled to an atom-dimer cavity.
In this setup, Rabi splitting, though obscured in the cavity waveguide,
can be resolved via the scattering spectrum of the auxiliary waveguide when the probe atom is weakly coupled to it.
Interestingly, a non-Hermitian phase transition takes place as this coupling increases.
Beyond this phase transition, coherent cavity-atom energy exchange is suppressed,
leading to collectively induced transparency.
The cavity-atom interaction exhibits distinct quantum phenomena
when the probe atom moves along the waveguide.
Our work sheds new light on atomic cavity QED.
\end{abstract}

\maketitle

\section{Introduction}
Optical cavities confine electromagnetic fields with light reflectors,
and produce discrete resonances that enhance light-matter
interactions~\cite{scully1997quantum,Haroche2006book,Agarwal2012}.
Light-matter interaction in optical cavities is related to the amplitudes of
localized optical fields~\cite{hennessy2007quantum}. A single atom interacting with a
cavity produces many quantum effects, such as Purcell effect~\cite{Goy1983CavityEmission},
Lamb shift~\cite{Heinzen1987VacuumShift}, and Rabi oscillations~\cite{Brune1996QuantumRabi}.
Cavity quantum electrodynamics (QED) has broad applications in quantum computation~\cite{Duan2004PhotonicComputation,
PhysRevA.69.062320,gu2017microwave} and photonic technologies~\cite{PhysRevLett.78.3221,Raimond2001CavityQED,Reiserer2015CavityNetworks}.
An alternative route to realize light reflectors employs quantum emitters
in waveguide quantum systems~\cite{Shen2005,PhysRevA.83.013825,PhysRevLett.117.133603,PhysRevLett.117.133604,niu2025light}.
A Fabry-P\'erot cavity can be realized by atomic mirrors~\cite{PhysRevA.78.063827,Chang2012AtomicMirrors,PhysRevA.93.023808,PhysRevA.93.033851,PhysRevLett.124.043603,ArranzRegidor2021Cavitylike,
PhysRevLett.131.103602,PhysRevA.110.033720}.
Particularly, effective cavity modes in open waveguides with continuous modes
are defined by dark states or subradiant states~\cite{Chang2012AtomicMirrors,albrecht2019subradiant} that enhance quantum coherence via collective effects~\cite{Sheremet2023CollectiveRadiance,Tudela2024}. Experimental demonstration of atomic cavity QED has been performed in superconducting quantum circuits~\cite{mirhosseini2019cavity} and magnonic
systems~\cite{Wang2026MagnonicMirrorArray,Wu2026CavityMagnonics}.

Different from discrete modes in
optical cavities, there are multiple supermodes with close energy levels in atomic cavities~\cite{PhysRevLett.131.103602}. Owing to unique properties of atomic cavities,
light-matter interaction produces novel cavity
QED phenomena~\cite{mirhosseini2019cavity,Wang2026MagnonicMirrorArray,Wu2026CavityMagnonics}. Recently, a tunable mirror made of two coupled atoms, i.e., an atom dimer, has been proposed~\cite{PhysRevLett.131.103602}. The internal coupling between atoms controls photonic reflection~\cite{nie2020nonreciprocal,PhysRevA.110.053716}, and modifies cavity-atom interaction. Interestingly, dark polaritons are formed by means of non-Hermitian couplings between cavity supermodes and the probe atom. Recent experiments have studied these couplings for Bragg and anti-Bragg cavities~\cite{Wu2026CavityMagnonics}. Moreover, the cavity-atom interaction depends on the position of the probe atom~\cite{PhysRevLett.131.103602,Sinha2025QuantumMirrors}, and gives rise to various non-Hermitian cavity QED phenomena~\cite{Wu2026CavityMagnonics}. However, because of the high reflectivity of atomic mirrors in the good-cavity regime, an incident optical field can hardly enter the cavity~\cite{mirhosseini2019cavity}. This makes it challenging to observe light-matter interaction in atomic cavities. An alternative way is to drive the probe atom directly~\cite{mirhosseini2019cavity,Xue2026PhotonAnomalousBlockade}.

In this work, we consider a cavity formed by two atom-dimers in a waveguide,
and study cavity QED with a probe atom.
This probe atom is coupled to an auxiliary waveguide~\cite{PhysRevA.92.063836,Li2026Controllable} which is used to detect cavity-atom interaction.
The couplings between the probe atom and cavity supermodes depend on
the position of the probe atom.
When the probe atom is placed in the cavity,
the subradiant and superradiant states coherently
and dissipatively couple to the probe atom, respectively.
 The cavity-atom coupling can be divided into weak- and strong-coupling regimes,
 which depend on direct coupling in atom-dimer mirrors
 and the probe atom's decay rates into the two waveguides.
 However, when the probe atom is located in a mirror or outside the cavity, it decouples from the dark supermode, but
 has non-Hermitian couplings with two non-resonant supermodes. The probe atom at different positions of the cavity produces distinct phenomena. 

This paper is organized as follows. In Sec.~\ref{sec:formalism}, we present
the two-waveguide cavity QED model and derive the scattering amplitudes
in the auxiliary waveguide. In Sec.~\ref{sec:sweet_spot}, we analyze how
the coupling within each atomic mirror and the probe atom's decay rates to both waveguides
control Rabi splitting and collectively induced transparency (CIT), and discuss
the non-Hermitian phase transition. Section~\ref{sec:spatial_mode_selection}
examines the position dependence of Rabi splitting and transparency
linewidths for a probe inside the cavity. In
Secs.~\ref{sec:probe_inside_left_mirror} and~\ref{sec:probe_outside_cavity},
we study cavity-atom interaction with the probe inside an atomic mirror
and outside the cavity, respectively, and analyze the resulting resonance
shifts. We discuss the experimental feasibility of our results in Sec.~\ref{sec:nonguided_loss_robustness}
and summarize our results in Sec.~\ref{sec:conclusion}.

\begin{figure}
    \centering
    \includegraphics[width=\columnwidth]{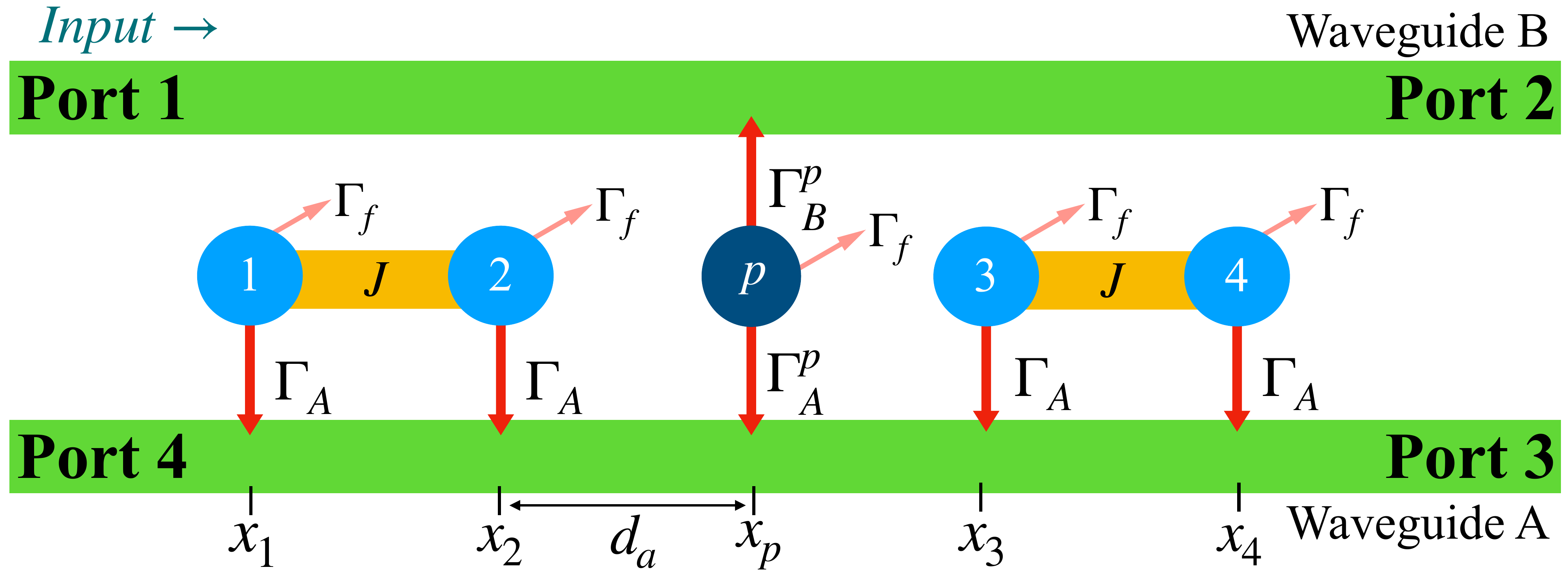}
    \caption{Atomic cavity QED in a two-waveguide structure. Cavity atoms 1, 2 and 3, 4 form
    two atom-dimer mirrors in cavity waveguide $A$. The probe atom~$p$ is
    coupled to both the cavity waveguide $A$ and the auxiliary waveguide $B$.  A photon incident from port~1 is scattered
    into the four labeled ports.}
    \label{fig:five_emitter_double_waveguide_model}
\end{figure}

\section{Atomic cavity QED}
\label{sec:formalism}

In this section, we describe the cavity-atom interaction and its
detection from the auxiliary waveguide. We first determine
the supermodes of the atomic cavity and their
position-dependent couplings to the probe atom. The contributions
of these cavity supermodes enter the Green's function of the probe atom through a feedback
self-energy, from which we obtain the reflection and transmission
amplitudes in the auxiliary waveguide.

\subsection{Atomic cavity}
As shown in Fig.~\ref{fig:five_emitter_double_waveguide_model}, four identical two-level atoms form two atom-dimer mirrors in waveguide $A$ with transition frequency
$\omega_0$ and direct coupling $J$ within each dimer. Atoms~1, 2 and~3, 4 lie at $x_1=0$, $x_2=\lambda_0/4$,
$x_3=5\lambda_0/4$, and $x_4=3\lambda_0/2$,
where $\lambda_0$ is the wavelength in waveguide $A$ at the
atomic transition frequency $\omega_0$.
Tracing out the guided field in the Markov approximation gives the
undriven master equation~\cite{PhysRevLett.131.103602} ($\hbar=1$)
\begin{equation}
    \dot\rho_c=-i[H_{\mathrm{m}}+H_{\mathrm{ph}},\rho_c]
    +\Dcal[\rho_c].
\label{eq:master_equation}
\end{equation}
The atomic mirrors are described by
\begin{align}
    H_{\mathrm{m}}
    &=\omega_0\sum_{i=1}^{4}\sigma_i^+\sigma_i^-
    +J(\sigma_1^+\sigma_2^-+\sigma_3^+\sigma_4^-+\mathrm{H.c.}),
\label{eq:H_AA}
\end{align}
with $\sigma_i^+=\ket{e_i}\bra{g_i}$ and $\sigma_i^-=(\sigma_i^+)^\dagger$.
The photon-mediated coupling between the mirror atoms is~\cite{PhysRevLett.106.020501,van2013photon}
\begin{align}
    H_{\mathrm{ph}}
    &=\Gamma_A\sum_{i,j=1}^{4}\sin(k_0|x_i-x_j|)
    \sigma_i^+\sigma_j^-,
\label{eq:H_ph}
\end{align}
with $k_0=2\pi/\lambda_0$. The dissipator takes the form~\cite{Lindblad1976Generators}
\begin{align}
    \Dcal[\rho_c]
    &=\sum_{i,j=1}^{4}K_{ij}\left(
    2\sigma_i^-\rho_c\sigma_j^+
    -\{\sigma_i^+\sigma_j^-,\rho_c\}\right),
\label{eq:lindblad_dissipator}
\end{align}
with $K_{ij}=\Gamma_A\cos(k_0|x_i-x_j|)+\Gamma_f\delta_{ij}$.
Here, $\Gamma_A$ and $\Gamma_f$ denote the decay rates to the cavity waveguide and
free space, respectively.

In the single-excitation basis $\ket{\tilde e_i}=\sigma_i^+\ket{g_c}$,
with $\ket{g_c}=\ket{g_1g_2g_3g_4}$, the effective non-Hermitian Hamiltonian is
\begin{equation}
\begin{aligned}
    H_{c}
    ={}&\omega_0\sum_{i=1}^{4}\ket{\tilde e_i}\bra{\tilde e_i}
    +J\bigl(\ket{\tilde e_1}\bra{\tilde e_2}
    +\ket{\tilde e_3}\bra{\tilde e_4}+\mathrm{H.c.}\bigr)
    \\
    &-i\sum_{i,j=1}^{4}
    (\Gamma_A e^{ik_0|x_i-x_j|}+\Gamma_f\delta_{ij})
    \ket{\tilde e_i}\bra{\tilde e_j}.
\end{aligned}
\label{eq:cavity_effective_hamiltonian}
\end{equation}
The single-excitation Hilbert space of the atomic cavity decomposes into two subspaces~\cite{PhysRevLett.131.103602}:
an antisymmetric subspace spanned by $\mathcal B_A=\{(\ket{\tilde e_1}-\ket{\tilde e_4})/\sqrt2,(\ket{\tilde e_2}-\ket{\tilde e_3})/\sqrt2\}$
and a symmetric subspace spanned by $\mathcal B_S=\{(\ket{\tilde e_1}+\ket{\tilde e_4})/\sqrt2,(\ket{\tilde e_2}+\ket{\tilde e_3})/\sqrt2\}$.
In the combined ordered basis $(\mathcal B_A,\mathcal B_S)$, the Hamiltonian takes the block-diagonal form
$H_c=\operatorname{diag}(H_A,H_S)$, with
\begin{align}
    H_A&=\begin{pmatrix}
    \omega_0-i(2\Gamma_A+\Gamma_f)&J\\
    J& \omega_0-i\Gamma_f
    \end{pmatrix},\label{eq:cavity_parity_blocks_A}\\
    H_S&=\begin{pmatrix}
     \omega_0-i\Gamma_f&J+2\Gamma_A\\
    J+2\Gamma_A& \omega_0-i(2\Gamma_A+\Gamma_f)
    \end{pmatrix}.
\label{eq:cavity_parity_blocks_S}
\end{align}
\begin{figure}
    \centering
    \includegraphics[width=\columnwidth]{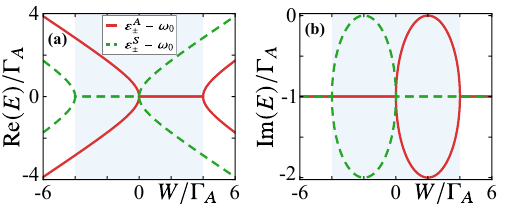}
    \caption{Eigenspectrum of the atomic cavity.
    (a) Real and (b) imaginary parts of
    $E=\varepsilon_\pm^\mu-\omega_0$ ($\mu=A,S$),
    with $W=2(J+\Gamma_A)$.
    The shading marks the anti-$\mathcal{PT}$-symmetric regimes
    $0<W/\Gamma_A<4$ for the antisymmetric subspace and
    $-4<W/\Gamma_A<0$ for the symmetric subspace.
    We consider $\Gamma_f=0$.}
    \label{fig:bare_cavity_eigenspectrum}
\end{figure}
The cavity eigenvalues in the antisymmetric subspace, as shown in Fig.~\ref{fig:bare_cavity_eigenspectrum}, are
\begin{align}
    \varepsilon_-^A&= \omega_0-i(\Gamma_A+\Gamma_f-\OmA),\label{eq:bare_cavity_eigenvalue_A_minus}\\
    \varepsilon_+^A&= \omega_0-i(\Gamma_A+\Gamma_f+\OmA),\label{eq:bare_cavity_eigenvalue_A_plus}
\end{align}
with $\OmA=\sqrt{\Gamma_A^2-J^2}$.
The eigenvalues in the symmetric subspace are
\begin{align}
    \varepsilon_-^S&= \omega_0 -\OmS -i(\Gamma_A+\Gamma_f),\label{eq:bare_cavity_eigenvalue_S_minus}\\
    \varepsilon_+^S&= \omega_0 +\OmS -i(\Gamma_A+\Gamma_f),
\label{eq:bare_cavity_eigenvalue_S_plus}
\end{align}
with $\OmS=\sqrt{(J+2\Gamma_A)^2-\Gamma_A^2}$.
The right and left eigenvectors of the cavity Hamiltonian are defined by
$ H_c\ket{\mu_s^R}=\varepsilon_s^\mu\ket{\mu_s^R},
\bra{\mu_s^L}H_c=\varepsilon_s^\mu\bra{\mu_s^L}, $
with $\mu=A,S$ and $s=+,-$, satisfying the conditions
$\braket{\mu_s^R}{\mu_s^R}=1$ and $\braket{\mu_s^L}{\nu_t^R}=\delta_{\mu\nu}\delta_{st}$~\cite{nie2020nonreciprocal}.
We refer to four eigenstates of $H_c$ as
the cavity supermodes. For simplicity, we denote right eigenvectors $\ket{A_\pm^R}$ and
$\ket{S_\pm^R}$ as $\ket{A_\pm}$ and $\ket{S_\pm}$,
respectively.

The parameter $W=2(J+\Gamma_A)$ tunes the properties of the atomic cavity
through the anti-$\mathcal{PT}$ phase transitions discussed in
Ref.~\cite{PhysRevLett.131.103602}.
In this work we mainly discuss $0< W< 4\Gamma_A$,
where we have degenerate superradiant and subradiant states $\ket{A_\pm}$ in the antisymmetric subspace,
and non-degenerate eigenstates $\ket{S_\pm}$ with equal decay in the symmetric subspace.
The good-cavity regime is near $W = 2\Gamma_A$, where $\ket{A_-}$ has a small decay rate~\cite{PhysRevLett.131.103602}.

\subsection{Atomic cavity coupled to a probe atom}

To detect the cavity supermodes $\ket{A_\pm}$ and $\ket{S_\pm}$, we introduce a probe atom coupled to
cavity waveguide $A$. However, the cavity-atom interaction is hardly resolved via the cavity waveguide,
due to the high reflectivity of atomic mirrors~\cite{mirhosseini2019cavity}.
Therefore, we couple the probe atom to an auxiliary waveguide $B$,
which directly drives the probe atom.
The probe atom has a transition frequency $\omega_0+\dw$ and position
$x_p$ in the cavity waveguide. We define $d_a=x_p-x_2$ as its signed
displacement from the inner atom of the left mirror.
The probe atom couples to waveguides $A$ and $B$ with decay rates $\Gamma_{A}^{p}$ and
$\Gamma_{B}^{p}$, respectively. We define $\sigma_p^+=\ket{e_p}\bra{g_p}$ and
$\sigma_p^-=(\sigma_p^+)^\dagger$, where $\ket{g_p}$ and $\ket{e_p}$ are
the ground and excited states of the probe atom, respectively.

We denote the ground state of the cavity-atom system as
$\ket{g}=\ket{g_cg_p}$. The probe excitation is
$\ket{\tilde e_p}=\sigma_p^+\ket{g}$.
The effective Hamiltonian becomes
\begin{equation}
\begin{aligned}
    \widetilde {H}
    ={}&H_{c}
    +[\omega_0+\dw-i(\Gamma_{A}^{p}+\Gamma_{B}^{p}+\Gamma_f)]\ket{\tilde e_p}\bra{\tilde e_p}
    \\
    &-\sum_{i=1}^{4}i\GAC e^{ik_0|x_i-x_p|}\bigl(
    \ket{\tilde e_i}\bra{\tilde e_p}
    + \mathrm{H.c.}\bigr),
\end{aligned}
\label{eq:Heff_real_space}
\end{equation}
with $\GAC=\sqrt{\Gamma_A\Gamma_{A}^{p}}$.
The couplings between the probe atom and cavity supermodes are
\begin{equation}
    g_{\alpha,L}^{r}\equiv\bra{\alpha^L}\widetilde H\ket{\tilde e_p},
    \qquad g_{\alpha,R}^{r}\equiv\bra{\tilde e_p}\widetilde H\ket{\alpha^R}.
\end{equation}
Here, $\alpha\in\{A_-,A_+,S_-,S_+\}$, and $r=\mathrm{cav}$,
$\mathrm{mir}$, or $\mathrm{out}$ indicates that the probe atom is placed inside the cavity, inside
an atomic mirror, or outside the cavity, respectively. The effective coupling
to supermode $\alpha$ is defined as
\begin{equation}
    g_\alpha^{r}=\sqrt{g_{\alpha,L}^{r}g_{\alpha,R}^{r}}.
    \label{eq:effective_modal_coupling}
\end{equation}
In the ordered basis
$\mathcal B_E= \{\ket{A_-},\ket{A_+},\ket{\tilde e_p},\ket{S_-},\ket{S_+}\}$
and its dual left basis, the effective Hamiltonian takes the form
\begin{equation}
    H_E^{(\dw)}(\phi)
    =
    \begin{pmatrix}
        D_A & \bm g_{A,L}^r(\phi) & 0_{2\times2}\\
        [\bm g_{A,R}^r(\phi)]^T & h_p(\dw) & [\bm g_{S,R}^r(\phi)]^T\\
        0_{2\times2} & \bm g_{S,L}^r(\phi) & D_S
    \end{pmatrix},
\label{eq:block_matrix}
\end{equation}
with
$D_A=\operatorname{diag}(\varepsilon_-^A,\varepsilon_+^A)$,
$D_S=\operatorname{diag}(\varepsilon_-^S,\varepsilon_+^S)$ and
$h_p(\dw)=\omega_0+\dw-i(\Gamma_{A}^{p}+\Gamma_{B}^{p}+\Gamma_f)$.
For a probe inside the cavity, $x_2<x_p<x_3$, the coupling vectors are
\begin{align}
    \bm g_{A,R}^{\mathrm{cav}}(\phi)
    &=\begin{pmatrix}g_{A-,R}^{\mathrm{cav}}\\g_{A+,R}^{\mathrm{cav}}\end{pmatrix}
    =\sin\phi\sqrt{\frac{\Gamma_A\Gamma_A^p W}{M_A}}
    \begin{pmatrix}1\\i\end{pmatrix},
    \label{eq:coupling_vectors_start}\\
    \bm g_{A,L}^{\mathrm{cav}}(\phi)
    &=\begin{pmatrix}g_{A-,L}^{\mathrm{cav}}\\g_{A+,L}^{\mathrm{cav}}\end{pmatrix}
    =\frac{M_A}{\OmA}\bm g_{A,R}^{\mathrm{cav}}(\phi),
    \\
    \bm g_{S,R}^{\mathrm{cav}}(\phi)
    &=\begin{pmatrix}g_{S-,R}^{\mathrm{cav}}\\g_{S+,R}^{\mathrm{cav}}\end{pmatrix}
    =\cos\phi\sqrt{\frac{\Gamma_A\Gamma_A^p W}{M_S}}
    \begin{pmatrix}1\\i\end{pmatrix},
    \\
    \bm g_{S,L}^{\mathrm{cav}}(\phi)
    &=\begin{pmatrix}g_{S-,L}^{\mathrm{cav}}\\g_{S+,L}^{\mathrm{cav}}\end{pmatrix}
    =i\frac{M_S}{\OmS}\bm g_{S,R}^{\mathrm{cav}}(\phi),
\label{eq:coupling_vectors}
\end{align}
with $M_A=\max(\Gamma_A,|J|)$,
$M_S=\max(\Gamma_A,|J+2\Gamma_A|)$, $\phi = k_0d_a$, and $W=2(\Gamma_A+J)$.
The parameter $W$ controls the atomic-mirror properties discussed in
Ref.~\cite{PhysRevLett.131.103602}.
Here, we note that the probe atom has couplings to the two subspaces proportional to $\sin\phi$ and
$\cos\phi$. More generally, the couplings between the probe atom and the cavity supermodes
are proportional to  $\sqrt{\Gamma_{A}^{p}}$. In contrast, $\Gamma_{B}^{p}$ changes the
probe atom's decay without changing these coupling vectors.

\subsection{Dual-waveguide scattering theory}

The auxiliary waveguide allows an incident field to excite the probe atom
directly, without passing through the atomic mirrors. The spectral response of the probe atom
reveals its interaction with the cavity supermodes.
We denote the driving Hamiltonian as
\begin{equation}
    H_{\rm drv}^{(B)}(t)
    =\eta_Be^{-i\omega t}\sigma_p^++\mathrm{H.c.},
\label{eq:H_drive_B}
\end{equation}
with $\eta_B=\sqrt{\Gamma_{B}^{p}}\,b_{\rm in}$.
Here $\omega$ is the incident-field frequency, and
$b_{\rm in}$ is the input-field amplitude.
In the weak-excitation limit, the linear response to the drive in
Eq.~\eqref{eq:H_drive_B} determines the single-photon scattering
amplitudes~\cite{Li2026Controllable,Fan2010IO,Caneva2015,Schneider2016GreenWQED}.
In the ordered basis $\mathcal B_E$, the steady-state excitation amplitudes
$\bm a_E=(a_-^A,a_+^A,c_p,a_-^S,a_+^S)^T$ of the cavity supermodes
($a_\pm^A,a_\pm^S$) and the probe atom ($c_p$) obey
\begin{equation}
    [\omega I_5-H_E^{(\dw)}(\phi)]\bm a_E=\eta_B\bm e_p,
\label{eq:driven_source_equation}
\end{equation}
where $\bm e_p=(0,0,1,0,0)^T$ indicates that the auxiliary waveguide drives
only the probe atom.
From Eq.~\eqref{eq:driven_source_equation}, the probe amplitude is given by
$c_p=\eta_B G_p$, with the probe Green's function
\begin{equation}
    G_p(\omega,\dw;\phi)
    =\bm e_p^T[\omega I_5-H_E^{(\dw)}(\phi)]^{-1}\bm e_p.
\label{eq:G33_definition}
\end{equation}
Eliminating the cavity-supermode amplitudes $a_\pm^A$ and $a_\pm^S$ from
Eq.~\eqref{eq:driven_source_equation} using the block structure of
$H_E^{(\dw)}(\phi)$ in Eq.~\eqref{eq:block_matrix}, we obtain
\begin{equation}
    G_p=\frac{1}{m_p-\Sigma_{\mathrm{fb}}}.
\label{eq:G33_self_energy}
\end{equation}
Here,
$m_p(\omega,\dw)=\omega-(\omega_0+\dw)+i(\Gamma_{A}^{p}+\Gamma_B^p+\Gamma_f)$
is the inverse Green's function of the probe atom in the absence of cavity feedback,
and the self-energy~\cite{Schneider2016GreenWQED}
$\Sigma_{\mathrm{fb}}=\Sigma_A+\Sigma_S$
contains contributions from the antisymmetric and symmetric subspaces, respectively, with
\begin{align}
    \Sigma_{A}
    &=\frac{(g_{A-}^{r})^2}{\omega-\varepsilon_-^A}
    +\frac{(g_{A+}^{r})^2}{\omega-\varepsilon_+^A},\label{eq:Sigma_cavity_eigenmode_decomposition_A}\\
    \Sigma_S &= \frac{(g_{S-}^{r})^2}{\omega-\varepsilon_-^S}
    +\frac{(g_{S+}^{r})^2}{\omega-\varepsilon_+^S}.
\label{eq:Sigma_cavity_eigenmode_decomposition_S}
\end{align}
For the intracavity couplings in Eqs.~\eqref{eq:coupling_vectors_start}--\eqref{eq:coupling_vectors}, we have
\begin{align}
    \Sigma_A&=
    \frac{4i(J+\Gamma_A)\GAC^2\sin^2\phi}
    {[\Delta+i(\Gamma_A+\Gamma_f)]^2-J^2+\Gamma_A^2},
\label{eq:SigmaA_schur}\\
    \Sigma_S&=
    -\frac{4i(J+\Gamma_A)\GAC^2\cos^2\phi}
    {[\Delta+i(\Gamma_A+\Gamma_f)]^2-(J+2\Gamma_A)^2+\Gamma_A^2},
\label{eq:SigmaS_schur}
\end{align}
where $\Delta = \omega-\omega_0$ is the detuning of the incident field
from the transition frequency of the cavity atoms $\omega_0$.
Each term in Eqs.~\eqref{eq:Sigma_cavity_eigenmode_decomposition_A}
and~\eqref{eq:Sigma_cavity_eigenmode_decomposition_S}
represents a cavity supermode's contribution to self-energy of the probe atom,
weighted by the square of the effective coupling to the probe atom.
For the probe atom inside the cavity, $(g_{A\pm}^{\mathrm{cav}})^2$ and $(g_{S\pm}^{\mathrm{cav}})^2$ are proportional
to $\sin^2\phi$ and $\cos^2\phi$, respectively
[see Eqs.~\eqref{eq:coupling_vectors_start}--\eqref{eq:coupling_vectors}].

The reflected and transmitted fields in waveguide $B$ are determined by the
amplitude of the probe atom. For the input from port 1 in
Fig.~\ref{fig:five_emitter_double_waveguide_model}, the reflection and transmission amplitudes satisfy~\cite{Fan2010IO,Caneva2015}
$b_{\rm r}=-i\sqrt{\Gamma_{B}^{p}}\,c_p$ and
$b_{\rm t}=b_{\rm in}-i\sqrt{\Gamma_{B}^{p}}\,c_p$, respectively.
Writing $S_{uv}$ for the scattering amplitude from input port $u$ to output
port $v$, we obtain
\begin{align}
    S_{11}&=-i\Gamma_{B}^{p}G_p
    =\frac{-i\Gamma_{B}^{p}}{m_p-\Sigma_A-\Sigma_S},
\label{eq:S11_G33}\\
    S_{12}&=1-i\Gamma_{B}^{p}G_p
    =1-\frac{i\Gamma_{B}^{p}}{m_p-\Sigma_A-\Sigma_S}.
\label{eq:S12_G33}
\end{align}
The corresponding reflection and transmission probabilities are $|S_{11}|^2$
and $|S_{12}|^2$. The transmitted field is the superposition of the incident
field and the field reradiated by the probe atom. Their interference depends on
the cavity-modified response of the probe atom. In the following, we first consider
$\phi=\pi/2$, i.e., $x_p = 0.5\lambda_0$, where only two antisymmetric supermodes $\ket{A_\pm}$ contribute to this
response.

\section{Spectral detection of cavity-atom interaction}
\label{sec:sweet_spot}

We consider a probe atom inside the cavity, $x_2<x_p<x_3$, and analyze
its scattering spectrum in waveguide $B$.
At the quarter-wavelength position $d_a=0.25\lambda_0$ ($\phi=\pi/2$)
from the left mirror, we first study the effects of the probe atom's
decay rates into the two waveguides and the coupling $J$ within each
atomic mirror.

\subsection{Simplified cavity-atom interaction}

At $\phi=\pi/2$, Eqs.~\eqref{eq:coupling_vectors_start}--\eqref{eq:coupling_vectors} give
$\bm g_{S,L}^{\mathrm{cav}}=\bm g_{S,R}^{\mathrm{cav}}=0$; then the cavity supermodes $\ket{S_\pm}$
decouple from the probe atom. Therefore, only $\ket{A_\pm}$ contribute to the
measured scattering spectrum.
The probe atom's Green's function in Eq.~\eqref{eq:G33_self_energy} reduces to
\begin{equation}
    \left.G_p\right|_{\phi=\pi/2}
    =
    \left(
        m_p(\omega,\dw)
        -
        \frac{(g_{A-}^{\mathrm{cav}})^2}{\omega-\varepsilon_-^A}
        -
        \frac{(g_{A+}^{\mathrm{cav}})^2}{\omega-\varepsilon_+^A}
    \right)^{-1}.
\label{eq:G33_quarter}
\end{equation}
For $0<W/\Gamma_A<4$,
$\ket{A_-}$ and $\ket{A_+}$ are the subradiant and superradiant
cavity eigenmodes, respectively, as shown in
Fig.~\ref{fig:bare_cavity_eigenspectrum}(b).
In the ordered basis
$\mathcal B_3=\{\ket{A_-},\ket{A_+},\ket{\tilde e_p}\}$,
the three-mode Hamiltonian is
\begin{equation}
    H_3
    =
    (\omega_0-i\Gamma_f)I_3+
    \begin{pmatrix}
        -i\kappa_-&0&g_{A-,L}^{\mathrm{cav}}\\
        0&-i\kappa_+&g_{A+,L}^{\mathrm{cav}}\\
        g_{A-,R}^{\mathrm{cav}}&g_{A+,R}^{\mathrm{cav}}&\dw-i\gamma_p
    \end{pmatrix},
\label{eq:H_sweet_three_mode}
\end{equation}
with $\gamma_p=\Gamma_B^p+\Gamma_A^p$,
$\kappa_\pm=\Gamma_A\pm\OmA$, $g_{A-,R}^{\mathrm{cav}}=\sqrt{\Gamma_A^p W}$,
$g_{A-,L}^{\mathrm{cav}}=\Gamma_Ag_{A-,R}^{\mathrm{cav}}/\OmA$,
$g_{A+,R}^{\mathrm{cav}}=ig_{A-,R}^{\mathrm{cav}}$ and $g_{A+,L}^{\mathrm{cav}}=ig_{A-,L}^{\mathrm{cav}}$.
Near $W=2\Gamma_A$, we take $\dw=0$
and adiabatically eliminate the rapidly decaying superradiant mode~\cite{Reiter2012EffectiveOperator}
under the conditions
$\max(|g_{A+,L}^{\mathrm{cav}}|,|g_{A+,R}^{\mathrm{cav}}|)/\kappa_+\ll1$ and
$|\varepsilon-\omega_0+i\Gamma_f|/\kappa_+\ll1$,
where $\varepsilon$ is an eigenvalue of the three-mode Hamiltonian.
In the remaining basis $\{\ket{A_-},\ket{\tilde e_p}\}$,
the effective Hamiltonian becomes
\begin{equation}
    H_{2}
    =
    (\omega_0-i\Gamma_f)I_2+
    \begin{pmatrix}
        -i\kappa_-&g_{A-,L}^{\mathrm{cav}}\\
        g_{A-,R}^{\mathrm{cav}}&-i\gamma'_p
    \end{pmatrix},
\label{eq:H_sweet_low_energy}
\end{equation}
with $\gamma'_p = \gamma_p-(g_{A-}^{\mathrm{cav}})^2/\kappa_+$.
The eigenvalues of Eq.~\eqref{eq:H_sweet_low_energy} are
\begin{equation}
    \lambda_\pm
    =
    \omega_0-i\Gamma_f-\frac{i}{2}
    (\kappa_-+\gamma'_p)
    \pm
    \sqrt{
        (g_{A-}^{\mathrm{cav}})^2
        -\frac{(\gamma'_p-\kappa_-)^2}{4}
    } .
\label{eq:three_knob_eigenvalues}
\end{equation}
The two-mode approximation describes the probe atom
coupled to a cavity subradiant mode.
As in conventional cavity QED~\cite{Reiserer2015CavityNetworks,Raimond2001CavityQED,Thompson1992NormalMode}, the coherent coupling $g_{A-}^{\mathrm{cav}}$
competes with the decay of the cavity and the probe atom,
$\kappa_-$ and $\gamma'_p$, respectively.
In the strong-coupling regime where $g_{A-}^{\mathrm{cav}}>\kappa_-,\gamma_p'$,
the two polariton eigenvalues $\lambda_\pm$ have distinct real parts.
However, this splitting does not by itself ensure a resolvable doublet in the
scattering spectrum~\cite{Lien2016Overdamped}.
Comparing the linewidth with the frequency separation in
Eq.~\eqref{eq:three_knob_eigenvalues} gives an approximate resolution
criterion,
\begin{equation}
    2\sqrt{(g_{A-}^{\mathrm{cav}})^2-\frac{(\gamma'_p-\kappa_-)^2}{4}}
    \gtrsim 2\Gamma_f+\kappa_-+\gamma'_p.
    \label{eq:resolved_rabi_peaks}
\end{equation}
In the following subsections, we vary $\Gamma_A^p$, $W$, and $\Gamma_B^p$
to study how coherent coupling and radiative decay shape the scattering
spectrum.

\subsection{The effect of the probe atom's decay into the cavity waveguide}

At $W=2\Gamma_A$ and $d_a=\lambda_0/4$, the couplings between the probe atom
and the cavity supermodes in the antisymmetric subspace are
\begin{align}
    g_{A-,L}^{\mathrm{cav}}=g_{A-,R}^{\mathrm{cav}}=g_{A-}^{\mathrm{cav}}&=g_0,
    \label{eq:good_cavity_couplings}\\
    g_{A+,L}^{\mathrm{cav}}=g_{A+,R}^{\mathrm{cav}}=g_{A+}^{\mathrm{cav}}&=i g_0,
    \label{eq:good_cavity_couplings_plus}
\end{align}
with $g_0\equiv\sqrt{2\Gamma_A\Gamma_A^p}$.
At this point, the decay rates satisfy
\begin{equation}
    \kappa_-=0,\quad \kappa_+=2\Gamma_A,\quad \gamma'_p=\Gamma_B^p.
\label{eq:good_cavity_decay_rates}
\end{equation}
The dark supermode $\ket{A_-}$ has no decay into waveguide $A$ and couples
coherently to the probe atom. For $\dw=\Gamma_f=0$,
Eq.~\eqref{eq:three_knob_eigenvalues} gives two polariton eigenvalues
\begin{equation}
    \lambda_\pm
    =
    \omega_0-\frac{i\Gamma_{B}^{p}}{2}
    \pm
    \sqrt{
        g_0^2-\frac{\bigl(\Gamma_{B}^{p}\bigr)^2}{4}
    }.
\label{eq:weak_loading_dark_polariton_eigenvalues}
\end{equation}
In the strong-coupling regime, the two eigenvalues have different
real parts, indicating Rabi splitting due to the coherent coupling between
the probe atom and the dark supermode.

\begin{figure}
    \centering
    \includegraphics[width=\columnwidth]{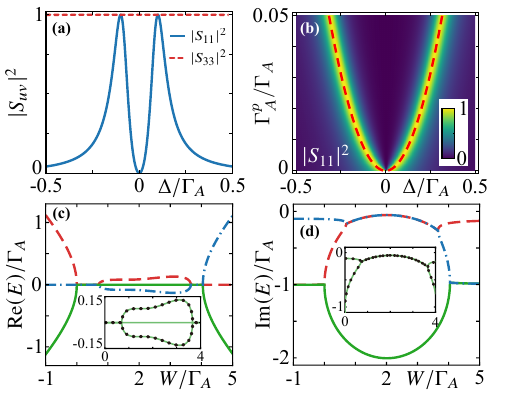}
    \caption{Two-waveguide detection of cavity-atom interaction.
    (a) Reflection spectra $|S_{11}|^2$ and $|S_{33}|^2$ in the two-
    and single-waveguide ($\Gamma_B^p = 0$) systems, respectively.
    (b) Reflection probability $|S_{11}|^2$ modified by $\Gamma_A^p$.
    The red-dashed curves denote
    $\Delta=\pm g_0=\pm\sqrt{2\Gamma_A\Gamma_{A}^{p}}$.
    (c,d) Eigenspectra of $H_3$ relative to $\omega_0$.
    The insets compare the results (green-solid curves)
    with the two-mode approximation in
    Eq.~\eqref{eq:three_knob_eigenvalues} (black dots).
    Here, we consider $W=2\Gamma_A$ in (a,b),
    $\Gamma_A^p/\Gamma_A=0.005$ in (a,c,d),
    $\Gamma_B^p/\Gamma_A=0.1$ for the dual-waveguide results,
    $\Gamma_B^p=0$ for the single-waveguide spectrum in (a),
    $d_a=0.25\lambda_0$, and $\dw=\Gamma_f=0$.}
    \label{fig:sweetspot_rabi}
\end{figure}

The high reflectivity of the atomic mirrors makes it difficult to detect
the cavity-atom interaction through waveguide $A$~\cite{Wu2026CavityMagnonics}. In Fig.~\ref{fig:sweetspot_rabi}(a),
incident photons from port 3 of waveguide $A$ are almost completely reflected, and the Rabi
splitting is difficult to resolve through the cavity waveguide in $|S_{33}|^2$. The incident field
from waveguide $B$ directly drives the probe atom and excites two polaritons,
producing two reflection peaks in $|S_{11}|^2$.
Increasing $\Gamma_{A}^{p}$ strengthens the coherent coupling between the probe
atom and the dark cavity supermode, so that the two reflection peaks in
Fig.~\ref{fig:sweetspot_rabi}(b) move farther apart. The peak separation is given by
\begin{equation}
\Delta_{\mathrm{split}}\simeq2g_0
=2\sqrt{2\Gamma_A\Gamma_{A}^{p}}.
\label{eq:Delta_split}
\end{equation}

Figures~\ref{fig:sweetspot_rabi}(c) and~\ref{fig:sweetspot_rabi}(d) show the eigenspectra of $H_3$.
Near $W = 2\Gamma_A$, the probe atom and the subradiant mode form
two polaritons with different frequencies, but equal small decay rates. Most of the
radiative decay is carried by the superradiant mode. Coherent cavity-atom
coupling exceeds the polaritons' decay rates, allowing the two Rabi splitting peaks to
be resolved.

\subsection{The effect of a lossy cavity}

\begin{figure}
    \centering
    \includegraphics[width=\columnwidth]{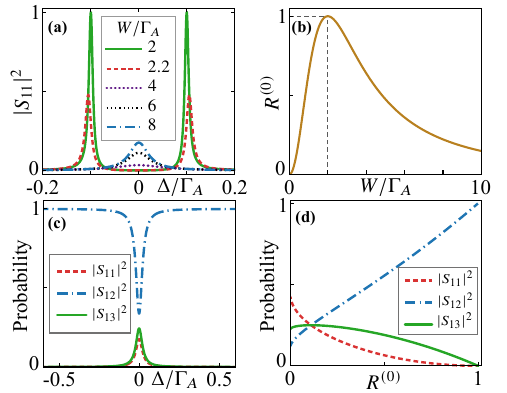}
    \caption{Effect of mirror reflectivity on photon scattering.
    (a) Reflection spectra $|S_{11}|^2$.
    (b) Atomic-mirror reflectivity $R^{(0)}$ at $\Delta=0$. Gray-dashed lines mark perfect reflection at
    $W=2\Gamma_A$.
    (c) Four-port scattering probabilities
    at $W/\Gamma_A=8$.
    (d) Scattering probabilities at $\Delta=0$. The results apply for both $W>2\Gamma_A$ and $0<W<2\Gamma_A$.
    In (c,d), $|S_{13}|^2=|S_{14}|^2$. We consider $\Gamma_{A}^{p}/\Gamma_A=0.005$,
    $\Gamma_{B}^{p}/\Gamma_A=0.01$, $d_a=0.25\lambda_0$, and
    $\dw=\Gamma_f=0$ in (a,c,d).}

    \label{fig:waveguide_regime_W}
\end{figure}

When $W$ deviates from the good-cavity point $W=2\Gamma_A$, the cavity subradiant
mode's decay rate $\kappa_-=\Gamma_A-\OmA$ increases
[see Fig.~\ref{fig:bare_cavity_eigenspectrum}(b)].
This radiative leakage
into waveguide $A$ suppresses coherent excitation exchange between the probe atom
and the cavity, causing the eigenvalues of $H_{2}$
to eventually coalesce at frequency $\omega_0$.
Figure~\ref{fig:waveguide_regime_W}(a) shows the reflection spectra in
waveguide $B$ for different values of $W$. At $W=2\Gamma_A$, the two
reflection peaks resolve the Rabi splitting of the polaritons.
As $W$
increases, the Rabi doublet disappears, leaving a
single peak at $\Delta=0$ produced by scattering from the probe atom.

The atomic mirror's reflectivity at $\Delta=0$ depends on
$W$ as~\cite{PhysRevLett.131.103602}
\begin{equation}
    R^{(0)}(W)
    =
    \frac{\Gamma_A^2W^2}
    {\left(\Gamma_A^2+\frac{W^2}{4}\right)^2}.
\label{eq:bare_mirror_reflectivity}
\end{equation}
At the good-cavity point $W=2\Gamma_A$, the atomic mirror is perfectly reflecting,
with $R^{(0)}=1$, as shown in Fig.~\ref{fig:waveguide_regime_W}(b). Moving $W$ away from this
point reduces the mirror reflectivity and weakens the confinement of the optical
field, increasing the subradiant mode's leakage $\kappa_-$ to waveguide $A$.

Figure~\ref{fig:waveguide_regime_W}(c) shows the four-port scattering spectra
at $W/\Gamma_A=8$, where the atomic-mirror reflectivity is low
[$R^{(0)}\simeq 0.22$].
Because the probe atom is most strongly excited at $\Delta=0$, the response
in the auxiliary waveguide exhibits a single reflection peak in $|S_{11}|^2$
and a corresponding transmission dip in $|S_{12}|^2$.
Meanwhile, photons scattered into the cavity waveguide escape through the
weakly reflecting mirrors; the resulting scattering probabilities into the
two propagation directions also peak at $\Delta = 0$, with $|S_{13}|^2=|S_{14}|^2$.

The effects of the mirror reflectivity $R^{(0)}$ on the scattering spectrum
are shown in Fig.~\ref{fig:waveguide_regime_W}(d).
At $R^{(0)}=1$, the perfectly reflecting mirrors prevent leakage into the
cavity waveguide ($|S_{13}|^2=|S_{14}|^2=0$), and the incident field is
completely transmitted in the auxiliary waveguide ($|S_{12}|^2=1$,
$|S_{11}|^2=0$).
As $R^{(0)}$ decreases, photons leak into the cavity waveguide through the
two atomic mirrors, giving nonzero $|S_{13}|^2=|S_{14}|^2$; meanwhile, the
reduced cavity confinement lowers the transmission $|S_{12}|^2$ and increases
the reflection $|S_{11}|^2$ in the auxiliary waveguide.

\subsection{The effect of the probe atom's decay into the auxiliary waveguide}

Even when the atomic mirrors are perfectly reflecting, the cavity-atom polaritons can
decay into the auxiliary waveguide.
Varying $\Gamma_B^p$ controls the competition between
this decay and coherent excitation exchange with the cavity supermode $\ket{A_-}$.
Increasing $\Gamma_B^p$ drives a passive $\mathcal{PT}$-symmetry-breaking phase
transition~\cite{Guo2009PassivePT} of the cavity-atom polaritons and suppresses Rabi oscillations.
For strong decay into waveguide $B$, destructive interference between the
incident drive and the excitation returning from the cavity supermode $\ket{A_-}$ produces
a narrow window of collectively induced transparency.

\begin{figure}
    \centering
    \includegraphics[width=\columnwidth]{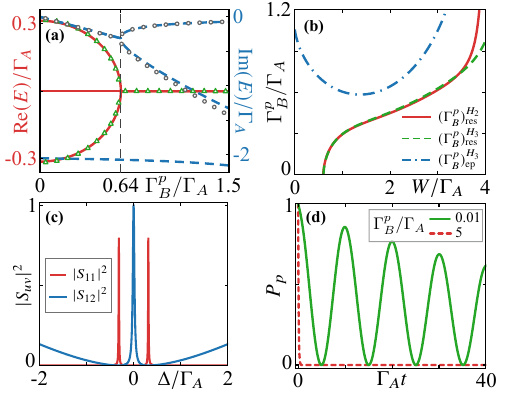}
    \caption{(a) Eigenspectra of $H_3$ and $H_2$ relative to $\omega_0$.
    Red-solid and blue-dashed curves show the real and imaginary parts
    for $H_3$, respectively; green open triangles and gray open circles
    show the corresponding results for $H_2$.
    The vertical gray-dashed
    line marks the exceptional point of $H_3$.
    (b) Resolution boundaries of the two reflection peaks
    $(\Gamma_B^p)_{\mathrm{res}}^{H_2}/\Gamma_A$ and
    $(\Gamma_B^p)_{\mathrm{res}}^{H_3}/\Gamma_A$, and the exceptional point
    $(\Gamma_B^p)_{\mathrm{ep}}^{H_3}/\Gamma_A$.
    (c) Reflection $|S_{11}|^2$ for
    $\Gamma_{B}^{p}/\Gamma_A=0.01$ and transmission $|S_{12}|^2$
    for $\Gamma_{B}^{p}/\Gamma_A=5$.
    (d) Free evolution of the probe population $P_p(t)$ from
    $\ket{\tilde e_p}$ under $H_3$.
    We consider $\Gamma_A^p/\Gamma_A=0.05$, $d_a=0.25\lambda_0$,
    and $\dw=\Gamma_f=0$ in (a)--(d), and $W=2\Gamma_A$ in (a,c,d).}
    \label{fig:rabi_to_transparency_boundary}
\end{figure}

\paragraph{Passive $\mathcal{PT}$-symmetry-breaking phase transition.}
At the good-cavity point $W=2\Gamma_A$, substituting
Eqs.~\eqref{eq:good_cavity_couplings} and~\eqref{eq:good_cavity_decay_rates}
into the two-mode Hamiltonian in Eq.~\eqref{eq:H_sweet_low_energy}, we obtain
\begin{equation}
    H_{2}-E_cI_2
    =
    \begin{pmatrix}
        i\dfrac{\Gamma_B^p}{2} & g_0\\
        g_0 & -i\dfrac{\Gamma_B^p}{2} 
    \end{pmatrix},
\label{eq:passive_PT_two_mode}
\end{equation}
with $E_c=\omega_0-i(\Gamma_f+\Gamma_B^p/2)$.
This two-mode Hamiltonian takes the standard
$\mathcal{PT}$-symmetric form~\cite{Ozdemir2019PT} after the common shift $E_c I_2$ is removed.
Increasing $\Gamma_B^p$ drives a passive
$\mathcal{PT}$-symmetry-breaking phase transition, with the exceptional point
$\Gamma_B^p=2g_0$
from Eq.~\eqref{eq:weak_loading_dark_polariton_eigenvalues}.

Figure~\ref{fig:rabi_to_transparency_boundary}(a) shows the eigenvalues of
the three-mode Hamiltonian $H_3$ and
the two-mode Hamiltonian $H_2$
in Eqs.~\eqref{eq:H_sweet_three_mode} and~\eqref{eq:H_sweet_low_energy}.
For the three-mode Hamiltonian $H_3$,
two polariton eigenvalues and their corresponding eigenvectors coalesce at the exceptional point
$(\Gamma_B^p)_{\mathrm{ep}}^{H_3}/\Gamma_A\simeq 0.64175$.
This exceptional point separates underdamped cavity-atom oscillations
from overdamped relaxation, as in conventional cavity QED~\cite{Lien2016Overdamped}.
The two-mode Hamiltonian in Eq.~\eqref{eq:passive_PT_two_mode} predicts an
exceptional point at $(\Gamma_B^p)_{\mathrm{ep}}^{H_2}/\Gamma_A\simeq0.63246$, about $1.45\%$
below the exact three-mode value of $(\Gamma_B^p)_{\mathrm{ep}}^{H_3}/\Gamma_A$.

However, distinct polariton frequencies do not by themselves ensure a
resolvable doublet in the scattering spectrum. To quantify the resolution condition of the doublet,
we compare the linewidth with the frequency separation of the eigenvalues of the Hamiltonians $H_2$ and $H_3$.
For the approximate two-mode Hamiltonian $H_2$,
taking equality in Eq.~\eqref{eq:resolved_rabi_peaks} defines the resolution boundary
$(\Gamma_B^p)_{\mathrm{res}}^{H_2}$.
Similarly, for the three-mode Hamiltonian $H_3$, we define
$(\Gamma_B^p)_{\mathrm{res}}^{H_3}$ by equating the frequency separation
of the two polariton eigenvalues to their linewidth.
Figure~\ref{fig:rabi_to_transparency_boundary}(b) compares these
resolution boundaries with the exceptional point $(\Gamma_B^p)_{\mathrm{ep}}^{H_3}$, from
which we can see $(\Gamma_B^p)_{\mathrm{res}}^{H_3}<(\Gamma_B^p)_{\mathrm{ep}}^{H_3}$.
The probe atom's decay rate to the auxiliary waveguide is required to be sufficiently below
$(\Gamma_B^p)_{\mathrm{ep}}^{H_3}$ to ensure a resolvable doublet.

For $\Gamma_{B}^{p}/\Gamma_A=0.01$, the waveguide-$B$ reflection spectrum $|S_{11}|^2$
in Fig.~\ref{fig:rabi_to_transparency_boundary}(c) has two narrow peaks due to
Rabi splitting. As $\Gamma_{B}^{p}$
increases, the decay suppresses coherent exchange between the probe atom
and the cavity, and the Rabi doublet disappears. At
$\Gamma_{B}^{p}/\Gamma_A=5$, the transmission spectrum $|S_{12}|^2$
exhibits a narrow window at $\Delta=0$, corresponding to collectively
induced transparency~\cite{Lei2023,ChengNie2024CIT,niu2025light,PhysRevA.94.053842}.
The probe dynamics in Fig.~\ref{fig:rabi_to_transparency_boundary}(d) show that
the Rabi oscillations between the probe atom and the atomic cavity vanish
at the larger $\Gamma_B^p$.

\paragraph{Collectively induced transparency.}

Substituting the good-cavity condition $W=2\Gamma_A$, $\Gamma_f = 0$, and $\dw = 0$ into
Eq.~\eqref{eq:G33_quarter}, we obtain the probe Green's function
\begin{equation}
    G_p(\Delta)=\left(
    \Delta+i\gamma_p
    -\frac{g_0^2}{\Delta}
    +\frac{g_0^2}{\Delta+2i\Gamma_A}
    \right)^{-1}.
\label{eq:subradiant_feedback}
\end{equation}
The last two terms describe the feedback self-energy from the cavity supermodes $\ket{A_-}$ and $\ket{A_+}$,
respectively. As $\Delta\to0$, $G_p\to0$, so the scattering amplitudes
at resonance satisfy $S_{11}(0)=0$ and $S_{12}(0)=1$.

\begin{figure}
    \centering
    \includegraphics[width=\columnwidth]{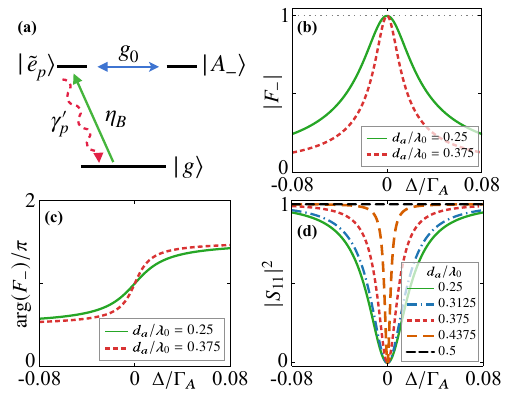}
    \caption{Mechanism of collectively induced transparency. (a) Effective
    energy-level scheme at $d_a=0.25\lambda_0$, with the superradiant mode $\ket{A_+}$ eliminated.
    (b) Magnitude $|F_-|$ of the subradiant feedback field at the probe, normalized to the drive.
    (c) Phase $\arg(F_-)$ of this field relative to the drive, in units of $\pi$.
    (d) Reflection probability
    $|S_{11}|^2=|\Gamma_B^p c_p/\eta_B|^2$.
    Panels (b)--(d) show the steady-state response.
    We consider $W=2\Gamma_A$, $\Gamma_A^p/\Gamma_A=0.05$,
    $\Gamma_B^p/\Gamma_A=5$, and $\dw=\Gamma_f=0$.}
    \label{fig:cit_level_scheme}
\end{figure}

The interference responsible for the transparency shown in Fig.~\ref{fig:rabi_to_transparency_boundary}(c)
can be understood from Fig.~\ref{fig:cit_level_scheme}(a).
When the probe atom is placed inside the cavity and $W=2\Gamma_A$,
the coupling between the dark supermode $\ket{A_-}$ and the
probe atom is $g_0\sin\phi$, with $\phi = k_0d_a$. We therefore define the feedback field
from $\ket{A_-}$ to the probe atom, normalized to the drive amplitude $\eta_B$, as
\begin{equation}
    F_-\equiv \frac{g_0\sin(\phi)a_-^A}{\eta_B}.
\end{equation}
From Eq.~\eqref{eq:driven_source_equation}, the steady-state equations for
the probe atom and the cavity modes $\ket{A_\pm}$ at $d_a = 0.25\lambda_0$ are
\begin{align}
    (\Delta+i\gamma_p)c_p&=\eta_B+a_-^A g_0+i g_0a_+^A,\\
    \Delta a_-^A&=g_0c_p,\\
    (\Delta+2i\Gamma_A)a_+^A&=i g_0c_p.
\end{align}
At $\Delta=0$, these equations give $c_p=a_+^A=0$ and
$g_0a_-^A=-\eta_B$. Thus $F_-=-1$, so the feedback field from $\ket{A_-}$ and the drive $\eta_B$ are
equal in magnitude and opposite in phase [Figs.~\ref{fig:cit_level_scheme}(b) and~\ref{fig:cit_level_scheme}(c)]. Near resonance, the superradiant
contribution is negligible. Destructive interference between the subradiant feedback and the drive
suppresses the probe excitation near $\Delta =0$ [see Fig.~\ref{fig:cit_level_scheme}(d)]
and its scattered field in waveguide $B$,
producing collectively induced transparency~\cite{niu2025light,ChengNie2024CIT}.

\section{Position-dependent cavity-atom interaction}
\label{sec:spatial_mode_selection}

We now vary the probe atom's position in the cavity, and generalize the analysis
at $d_a=0.25\lambda_0$ in Sec.~\ref{sec:sweet_spot}.
The bare cavity's eigenvalues remain unchanged, while the couplings to
$\ket{A_\pm}$ and $\ket{S_\pm}$ vary as $\sin\phi$ and $\cos\phi$,
respectively
[see Eqs.~\eqref{eq:coupling_vectors_start}--\eqref{eq:coupling_vectors}].
At a general position, the cavity supermodes in both antisymmetric and symmetric subspaces contribute to
the spectra measured in waveguide $B$, as shown in Eqs.~\eqref{eq:SigmaA_schur} and~\eqref{eq:SigmaS_schur}.

\subsection{Rabi splitting}
\suppressfloats[t]

\begin{figure}
    \centering
    \includegraphics[width=\columnwidth]{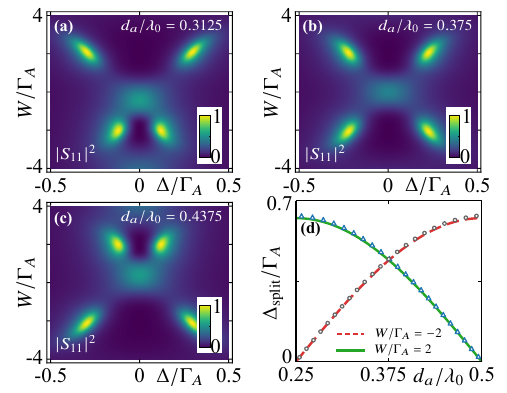}
    \caption{Position-dependent Rabi splitting.
    (a)--(c) Reflection spectra $|S_{11}|^2$ at different probe positions.
    (d) Spectral separation $\Delta_{\mathrm{split}}$ between the two reflection peaks.
    Blue triangles and gray circles show the corresponding approximate
    results in Eq.~\eqref{eq:rabi_position_splitting}.
    We consider $\Gamma_A^p/\Gamma_A=0.05$ and $\dw=\Gamma_f=0$ in
    (a)--(d), $\Gamma_B^p/\Gamma_A=0.1$ in (a)--(c), and
    $\Gamma_B^p/\Gamma_A=0.01$ in (d).}
    \label{fig:probe_position_rabi}
\end{figure}

For $\Gamma_B^p/\Gamma_A=0.1$,
Figs.~\ref{fig:probe_position_rabi}(a)--\ref{fig:probe_position_rabi}(c)
show the reflection spectra $|S_{11}|^2$ at three probe positions.
The doublets near $W=2\Gamma_A$ and $-2\Gamma_A$ involve the subradiant
modes $\ket{A_-}$ and $\ket{S_+}$, respectively.
For $\dw=\Gamma_f=0$ in the strong-coupling regime,
Eq.~\eqref{eq:Delta_split} and the spatial coupling factors give the
approximate peak separation
\begin{equation}
    \Delta_{\mathrm{split}}\simeq
    \begin{cases}
        2g_0|\sin\phi|, & W=2\Gamma_A,\\
        2g_0|\cos\phi|, & W=-2\Gamma_A.
    \end{cases}
\label{eq:rabi_position_splitting}
\end{equation}

As the probe atom moves from $d_a=0.25\lambda_0$ toward
$0.5\lambda_0$, its coupling to $\ket{A_-}$ is reduced,
and the two
reflection peaks near $W=2\Gamma_A$ move closer to each other.
At the same time, the increased
coupling to $\ket{S_+}$ separates the peaks near $W=-2\Gamma_A$.
These opposite behaviors are shown in Fig.~\ref{fig:probe_position_rabi}(d),
compared with the approximate result in Eq.~\eqref{eq:rabi_position_splitting}.
At $d_a=0.375\lambda_0$, the two coupling strengths are equal, producing
equal splittings at $W=\pm2\Gamma_A$.
The probe atom decouples from $\ket{S_+}$ ($\ket{A_-}$)
at $d_a=0.25\lambda_0$ ($d_a=0.5\lambda_0$),
where the corresponding doublet disappears.

\subsection{Collectively induced transparency}

\begin{figure}
    \centering
    \includegraphics[width=\columnwidth]{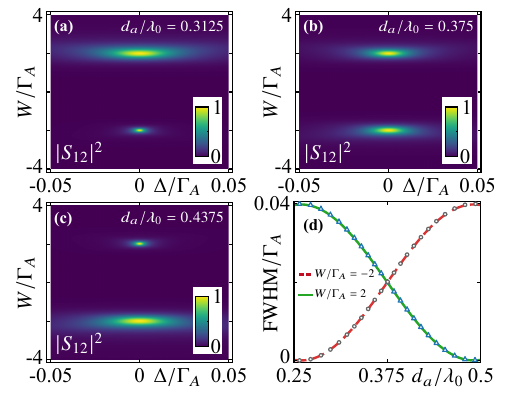}
    \caption{Position-dependent collectively induced transparency.
    (a)--(c) Transmission spectra $|S_{12}|^2$ at different probe positions.
    (d) Full width at half maximum (FWHM) of the transparency windows.
    Blue triangles and gray circles show the corresponding approximate
    results in Eq.~\eqref{eq:cit_position_width}.
    The FWHM is measured between the two $|S_{12}|^2=1/2$ crossings nearest
    $\Delta=0$. We consider $\Gamma_A^p/\Gamma_A=0.05$,
    $\Gamma_B^p/\Gamma_A=5$, and $\dw=\Gamma_f=0$.}
    \label{fig:probe_position_heatmaps}
\end{figure}

For $\Gamma_B^p/\Gamma_A=5$,
Figs.~\ref{fig:probe_position_heatmaps}(a)--\ref{fig:probe_position_heatmaps}(c)
show the transmission spectra $|S_{12}|^2$ at three probe positions.
The narrow transparency windows near $W=2\Gamma_A$ and $-2\Gamma_A$
are produced by destructive interference between the incident drive and
feedback from the subradiant modes $\ket{A_-}$ and $\ket{S_+}$, respectively.

As the probe atom moves from $d_a=0.25\lambda_0$ toward $0.5\lambda_0$,
its coupling to $\ket{A_-}$ decreases. At $W=2\Gamma_A$, the destructive
interference discussed in Sec.~\ref{sec:sweet_spot} still gives $c_p=0$
at $\Delta=0$ for nonzero coupling.
As the coupling weakens, $|F_-|$ falls more rapidly with increasing
$|\Delta|$ [Fig.~\ref{fig:cit_level_scheme}(b)], and the phase of $F_-$
departs more rapidly from $\pi$ [Fig.~\ref{fig:cit_level_scheme}(c)].
Destructive interference therefore suppresses the probe excitation over a
smaller range of detunings, and the dip in the reflection spectrum $|S_{11}|^2\propto |c_p|^2$
becomes narrower in Fig.~\ref{fig:cit_level_scheme}(d).

For $\dw=\Gamma_f=0$ and large $\Gamma_B^p$, the full width at half maximum
(FWHM) of a narrow transparency window is approximately
\begin{equation}
    \operatorname{FWHM}\simeq
    \frac{2g_0^2}{\Gamma_B^p}
    \begin{cases}
        \sin^2\phi, & W=2\Gamma_A,\\
        \cos^2\phi, & W=-2\Gamma_A,
    \end{cases}
\label{eq:cit_position_width}
\end{equation}
as shown in Appendix~\ref{app:cit_position_width}.
The position-dependent factors $\sin^2\phi$ and $\cos^2\phi$ come from the
couplings to the two subradiant modes $\ket{A_-}$ and $\ket{S_+}$, respectively.
As the coupling to $\ket{A_-}$
decreases, the coupling to $\ket{S_+}$ increases and broadens the transparency
window at $W=-2\Gamma_A$. These opposite changes are shown in
Fig.~\ref{fig:probe_position_heatmaps}(d),
compared with the approximate FWHM in Eq.~\eqref{eq:cit_position_width}.
At $d_a=0.375\lambda_0$,
the two coupling strengths are equal, producing equal widths at
$W=\pm2\Gamma_A$. Each window disappears when the probe atom decouples
from the corresponding subradiant mode.

\section{Cavity QED with the probe atom inside an atomic mirror}
\label{sec:probe_inside_left_mirror}

\begin{figure*}[t]
    \centering
    \includegraphics[width=\textwidth]{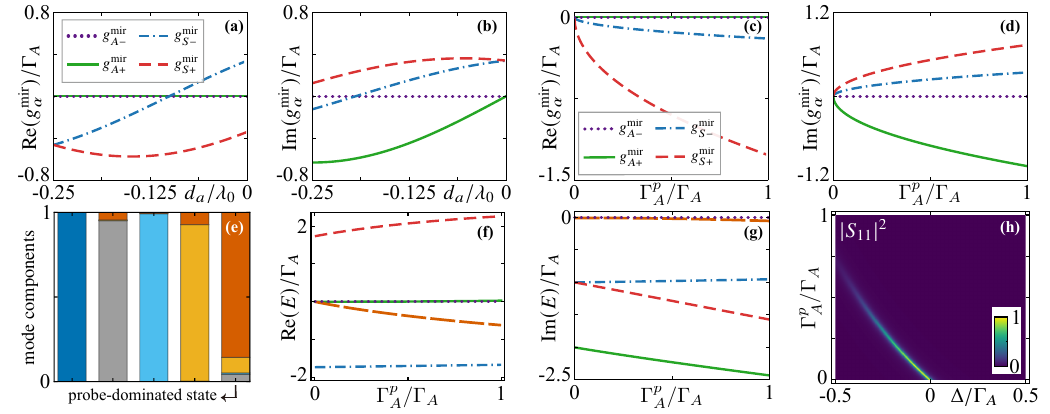}
    \caption{Cavity-atom interaction with the probe inside an atomic mirror.
    (a),(c) Real and (b),(d) imaginary parts of the effective couplings
    $g_\alpha^{\mathrm{mir}}/\Gamma_A$ between the probe atom and the four cavity supermodes.
    (e) Mode components of eigenstates in the cavity-atom system.
    The components $|\beta_i^{A_-}|^2$, $|\beta_i^{A_+}|^2$, $|\beta_i^{S_-}|^2$,
    $|\beta_i^{S_+}|^2$ and $|\beta_i^p|^2$ are shown in blue, gray,
    light blue, yellow and orange, respectively.
    (f),(g) Eigenspectra of the effective Hamiltonian $\widetilde {H}$ relative to $\omega_0$.
    The orange-dashed curves denote the probe-dominated eigenstate.
    (h) Reflection spectrum $|S_{11}|^2$. We consider $\Gamma_A^p/\Gamma_A=0.2$ in
    (a,b,e), $d_a=-0.125\lambda_0$ in (c)--(h),
    $\Gamma_B^p/\Gamma_A=0.01$, $W=2\Gamma_A$, and $\dw=\Gamma_f=0$ in (a)--(h).}
    \label{fig:mirror_inside_controlled_resonance_shift}
\end{figure*}

We now place the probe atom inside the left atomic mirror,
$x_1<x_p<x_2$ (equivalently $-\lambda_0/4<d_a<0$).
The couplings in Eqs.~\eqref{eq:coupling_vectors_start}--\eqref{eq:coupling_vectors} no longer
apply at these probe positions. We therefore calculate the couplings to the cavity
supermodes from the Hamiltonian in Eq.~\eqref{eq:Heff_real_space}.

Figures~\ref{fig:mirror_inside_controlled_resonance_shift}(a)
and~\ref{fig:mirror_inside_controlled_resonance_shift}(b) show the effective
couplings $g_\alpha^{\mathrm{mir}}$ at $W=2\Gamma_A$,
as defined in Eq.~\eqref{eq:effective_modal_coupling}.
The supermode $\ket{A_-}$ decouples from the probe atom
[see Appendix~\ref{app:spatial_selection_rule}].
The probe atom couples dissipatively to the supermode $\ket{A_+}$,
while the couplings to the symmetric modes $\ket{S_\pm}$ generally have
both coherent and dissipative components.
Here, $\ket{S_\pm}$ have frequencies different from that of the probe atom.
These three modes determine
the optical response of the cavity-atom interacting system.

We fix the probe atom at the mirror midpoint $d_a=-0.125\lambda_0$ and vary
$\Gamma_A^p$. The couplings between the probe atom and cavity supermodes
grow as $\sqrt{\Gamma_A^p}$, as shown
in Figs.~\ref{fig:mirror_inside_controlled_resonance_shift}(c)
and~\ref{fig:mirror_inside_controlled_resonance_shift}(d).
The coherent coupling to $\ket{S_+}$ is stronger than that to $\ket{S_-}$.
We describe the eigenstates of the cavity-atom system as
\begin{equation}
\ket{\psi_i}=
\beta_{i}^{A_-} \ket{A_-}+\beta_{i}^{A_+} \ket{A_+}+
\beta_{i}^p \ket{\tilde e_p} + \beta_{i}^{S_-} \ket{S_-} + \beta_{i}^{S_+} \ket{S_+},
\end{equation}
with $\sum_{\alpha}|\beta_{i}^\alpha|^2=1$, $\alpha=A_-,A_+,p,S_-,S_+$ and $i = 1, 2, 3, 4, 5$.
Figure~\ref{fig:mirror_inside_controlled_resonance_shift}(e) shows that
the probe-dominated eigenstate has its largest cavity-supermode component
in $\ket{S_+}$.
As the coupling increases, the probe-dominated eigenstate shifts to a lower frequency
while retaining a small decay rate
[see Figs.~\ref{fig:mirror_inside_controlled_resonance_shift}(f) and~\ref{fig:mirror_inside_controlled_resonance_shift}(g)].
The frequency of the $\ket{S_+}$-dominated eigenstate increases at the same time.
The probe-dominated eigenstate can be detected in the reflection spectrum,
as shown in Fig.~\ref{fig:mirror_inside_controlled_resonance_shift}(h).
A reflection peak moves toward negative detuning as $\Gamma_A^p$ increases.

As $\Gamma_A^p$ increases, the decay of the probe atom into waveguide $A$ is enhanced.
At the same time,
the dissipative couplings between the
probe atom and cavity supermodes become stronger,
as shown in Fig.~\ref{fig:mirror_inside_controlled_resonance_shift}(d).
The cavity-atom interaction gives rise to nontrivial collective quantum effects,
in which the cavity supermodes $\ket{A_+}$ and $\ket{S_+}$ absorb the decay of the probe atom
[see Fig.~\ref{fig:mirror_inside_controlled_resonance_shift}(g)].
As a result, the probe-dominated eigenstate retains a small decay rate.
Waveguide $B$ provides an additional decay channel through the probe atom.
The small decay rate allows the interaction-induced frequency shift to
be resolved as a narrow reflection peak in
Fig.~\ref{fig:mirror_inside_controlled_resonance_shift}(h).

\section{Cavity QED with the probe atom outside the cavity}
\label{sec:probe_outside_cavity}

\begin{figure*}[t]
    \centering
    \includegraphics[width=\textwidth]{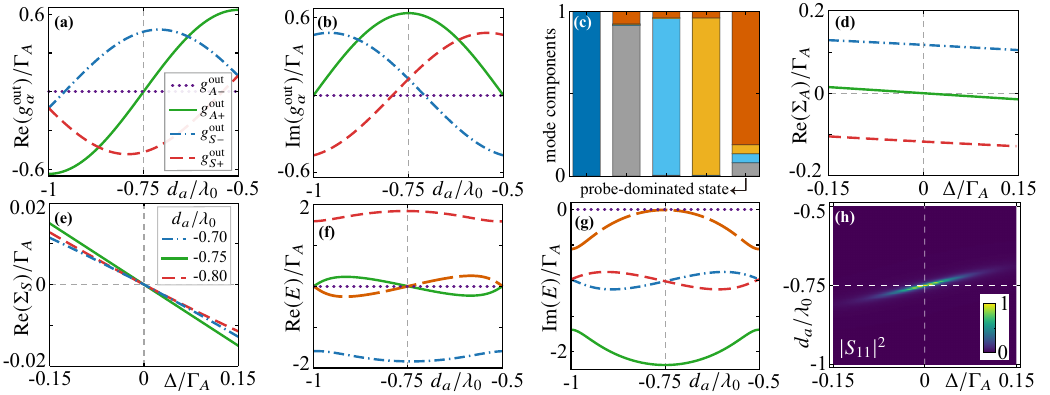}
    \caption{Cavity-atom interaction with the probe outside the atomic cavity.
    (a) Real and (b) imaginary parts of the effective couplings
    $g_\alpha^{\mathrm{out}}/\Gamma_A$ between the probe atom and four cavity supermodes.
    (c) Mode components of eigenstates in the cavity-atom system.
    The components $|\beta_i^{A_-}|^2$, $|\beta_i^{A_+}|^2$, $|\beta_i^{S_-}|^2$,
    $|\beta_i^{S_+}|^2$ and $|\beta_i^p|^2$ are shown in blue, gray,
    light blue, yellow and orange, respectively.
    (d),(e) Real parts of the probe self-energy contributions
    $\Sigma_A/\Gamma_A$ and $\Sigma_S/\Gamma_A$ at different probe positions.
    These two panels share the same legend.
    (f),(g) Eigenspectra of the effective Hamiltonian $\widetilde {H}$ relative to $\omega_0$.
    The orange-dashed curves denote the probe-dominated eigenstate.
    (h) Reflection spectrum $|S_{11}|^2$. White-dashed lines mark $\Delta=0$
    and $d_a=-0.75\lambda_0$. We consider $d_a=-0.75\lambda_0$ in (c),
    $\Gamma_A^p/\Gamma_A=0.2$, $\Gamma_B^p/\Gamma_A=0.01$,
    $W=2\Gamma_A$, and $\dw=\Gamma_f=0$ in (a)--(h).}
    \label{fig:external_gammaC_phase_shift}
\end{figure*}

We now place the probe atom outside the cavity,
$x_p<x_1$, or equivalently $d_a<-\lambda_0/4$, and set
$W=2\Gamma_A$ with $\dw=\Gamma_f=0$.
The dark cavity supermode $\ket{A_-}$ once again decouples from the probe atom
[see Appendix~\ref{app:spatial_selection_rule}].
The scattering spectrum is therefore determined by the interaction between the probe atom and
the cavity supermodes $\ket{A_+}$ and $\ket{S_\pm}$.

The couplings obtained from Eq.~\eqref{eq:Heff_real_space} share
a common propagation phase when the probe atom is placed outside the cavity.
The effective couplings in Eq.~\eqref{eq:effective_modal_coupling} then satisfy
\begin{equation}
    g_\alpha^{\mathrm{out}}(d_a,\Gamma_{A}^{p})
    \propto \sqrt{\Gamma_{A}^{p}}e^{-ik_0d_a},
\label{eq:outside_modal_coupling_scaling}
\end{equation}
with $\alpha=A_+,S_-,S_+$.
Figures~\ref{fig:external_gammaC_phase_shift}(a)
and~\ref{fig:external_gammaC_phase_shift}(b) show that the real and
imaginary parts vary sinusoidally with position.
At $d_a=-0.75\lambda_0$, the coupling to $\ket{A_+}$ is purely dissipative,
whereas the couplings to $\ket{S_\pm}$ have opposite real parts and equal imaginary parts.

The couplings between the probe atom and cavity supermodes
give rise to four hybridized eigenstates.
At $d_a=-0.75\lambda_0$, Fig.~\ref{fig:external_gammaC_phase_shift}(c) shows that
the probe-dominated eigenstate hybridizes with $\ket{A_+}$ and has equal components
in the off-resonant symmetric supermodes $\ket{S_-}$ and $\ket{S_+}$,
which have bare frequencies $\omega_0-\Omega_S$ and $\omega_0+\Omega_S$, respectively
[see Eqs.~\eqref{eq:bare_cavity_eigenvalue_S_minus} and~\eqref{eq:bare_cavity_eigenvalue_S_plus}].
To determine how the two cavity subspaces shift the frequency of the
probe-dominated eigenstate as $d_a$ varies, we evaluate the self-energy
in Eqs.~\eqref{eq:Sigma_cavity_eigenmode_decomposition_A}
and~\eqref{eq:Sigma_cavity_eigenmode_decomposition_S} for $d_a<-\lambda_0/4$:
\begin{align}
    \Sigma_A(\Delta)&=\frac{2\Gamma_A\Gamma_A^p e^{-2ik_0 d_a}}{\Delta+2i\Gamma_A},
    \label{eq:SigmaA_out}\\
    \Sigma_S(\Delta)&=-\frac{2\Gamma_A\Gamma_A^p \Delta\, e^{-2ik_0 d_a}}{(\Delta+i\Gamma_A)^2-\Omega_S^2}.
    \label{eq:SigmaS_out}
\end{align}
With $\ket{A_-}$ decoupled, $\Sigma_A(\Delta)$ originates solely from the
superradiant mode $\ket{A_+}$ [Eq.~\eqref{eq:bare_cavity_eigenvalue_A_plus}]
and reduces to
\begin{equation}
    \Sigma_A(0)=\Gamma_A^p\bigl[-\sin(2k_0 d_a)-i\cos(2k_0 d_a)\bigr],
    \label{eq:SigmaA_out_res}
\end{equation}
at $\Delta=0$.
Figure~\ref{fig:external_gammaC_phase_shift}(d) shows $\mathrm{Re}(\Sigma_A)/\Gamma_A$
at three probe positions. At $d_a=-0.75\lambda_0$, the coupling to $\ket{A_+}$ is
purely dissipative [see Figs.~\ref{fig:external_gammaC_phase_shift}(a) and~\ref{fig:external_gammaC_phase_shift}(b)],
so $\Sigma_A(0)=i\Gamma_A^p$ is purely imaginary and
$\mathrm{Re}[\Sigma_A(0)]=0$. Moving the probe atom away from $d_a=-0.75\lambda_0$
makes $g_{A+}^{\mathrm{out}}$ complex,
and yields a nonzero real part $-\Gamma_A^p\sin(2k_0 d_a)$.
In contrast, we have $\Sigma_S(0)=0$
for all external probe positions $d_a<-\lambda_0/4$.
As shown in Fig.~\ref{fig:external_gammaC_phase_shift}(e),
$\mathrm{Re}(\Sigma_S)/\Gamma_A$ vanishes at $\Delta=0$ for all three positions
and contributes only a minor energy shift away from $\Delta = 0$.
Consequently, the position-dependent frequency shift of the probe-dominated
eigenstate in Fig.~\ref{fig:external_gammaC_phase_shift}(f) (orange-dashed curve)
is dominated by $\Sigma_A$.
Its frequency stays at $\omega_0$ at $d_a=-0.75\lambda_0$, and shifts away from
$\omega_0$ when the probe atom moves off this position.

The position-dependent couplings also control the decay of the probe-dominated eigenstate.
Figure~\ref{fig:external_gammaC_phase_shift}(g) shows a small
decay rate of the probe-dominated eigenstate at $d_a=-0.75\lambda_0$,
which originates from the collective quantum effect
between the probe atom and the cavity supermodes.
The decay of the probe-dominated state is
mainly absorbed by the superradiant state $\ket{A_+}$ through dissipative couplings
[see the green-solid curve in Fig.~\ref{fig:external_gammaC_phase_shift}(b),
and the green-solid and orange-dashed curves in Fig.~\ref{fig:external_gammaC_phase_shift}(g)].
The decay rate of the probe-dominated eigenstate increases
when the probe atom is moved away from $d_a = -0.75\lambda_0$,
because of the reduced collective quantum effect.
The small decay rate of the probe-dominated eigenstate allows its frequency shift to be resolved
in the reflection spectrum, as shown in Fig.~\ref{fig:external_gammaC_phase_shift}(h).
At $d_a=-0.75\lambda_0$, the probe-dominated state
produces a narrow peak at $\Delta=0$.
The reflection peak shifts when the probe atom is moved away from this point.

\section{Experimental feasibility}
\label{sec:nonguided_loss_robustness}
\begin{figure}
    \centering
    \includegraphics[width=\columnwidth]{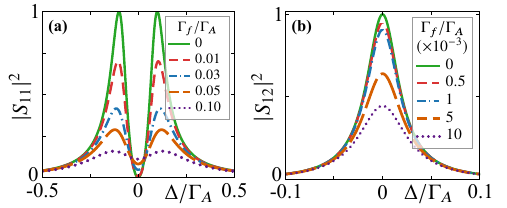}
    \caption{Effect of free-space dissipation at $d_a = 0.25\lambda_0$.
    (a) Reflection spectra $|S_{11}|^2$ in waveguide $B$ for Rabi splitting.
    (b) Transmission spectra $|S_{12}|^2$ in waveguide $B$ for
    CIT. We consider $\Gamma_A^p/\Gamma_A=0.005$, $\Gamma_B^p/\Gamma_A=0.1$
    in (a), $\Gamma_A^p/\Gamma_A=0.05$, $\Gamma_B^p/\Gamma_A=5$
    in (b), $W=2\Gamma_A$ and $\dw=0$ in (a,b).}
    \label{fig:gf_robustness}
\end{figure}

In experiments, atoms coupled to waveguides have free-space dissipation. Here, we consider homogeneous free-space dissipation $\Gamma_f$ for all atoms.
Figure~\ref{fig:gf_robustness} shows the influence of $\Gamma_f$ on Rabi splitting
and CIT discussed in Sec.~\ref{sec:sweet_spot}.
In Fig.~\ref{fig:gf_robustness}(a), increasing $\Gamma_f$ broadens the
two reflection peaks and lowers their heights. A clear doublet persists
at $\Gamma_f/\Gamma_A=0.05$. Therefore, the Rabi splitting remains observable
by means of photon scattering even with finite free-space dissipation.
The transmission peak of CIT in Fig.~\ref{fig:gf_robustness}(b) remains
centered at $\Delta=0$ as $\Gamma_f$ increases. Its height decreases
from unity, but a narrow transparency window is still visible at
$\Gamma_f/\Gamma_A=0.01$. Such weak free-space dissipation can be realized in superconducting quantum
circuits, where artificial atoms are strongly coupled to one-dimensional microwave
waveguides~\cite{mirhosseini2019cavity,niu2025light}.
In Ref.~\cite{mirhosseini2019cavity}, transmon qubits coupled to a
coplanar waveguide show the Purcell factor up to $200$,
corresponding to the free-space dissipation
$\Gamma_f = 0.005\Gamma_A$.
This makes both the Rabi splitting in Fig.~\ref{fig:gf_robustness}(a) and
CIT effect in Fig.~\ref{fig:gf_robustness}(b)
accessible in experiments.

Superconducting circuits also provide the controllability needed to implement
the remaining elements of our scheme.
The mirror and probe atoms can be realized with transmon
qubits coupled to a one-dimensional transmission
line~\cite{mirhosseini2019cavity,van2013photon}.
Within each atom-dimer mirror, the direct coupling $J$ can be engineered and
dynamically tuned via superconducting couplers~\cite{PhysRevLett.113.220502},
allowing the mirror reflectivity and the parameter $W=2(J+\Gamma_A)$ to be
controlled.
Photon transfer between two waveguides via a single transmon qubit has
been demonstrated experimentally~\cite{Mutsenik2026TwoWaveguides}.

\section{Conclusion}
\label{sec:conclusion}

In this work, we propose a dual-waveguide scheme for detecting
cavity-atom interaction in an atomic cavity formed by two atom-dimer
mirrors. The auxiliary waveguide directly drives the probe atom and
allows Rabi splitting to be resolved in the good-cavity regime.
From the non-Hermitian effective Hamiltonian, we figure out how
cavity supermodes contribute to the scattering spectra.
Increasing the probe atom's decay into the auxiliary waveguide
suppresses coherent energy exchange and produces collectively induced
transparency. The cavity-atom polaritons also undergo a non-Hermitian
phase transition as this decay rate increases.
Inside the cavity, the position of probe atom controls the couplings to cavity
supermodes and modifies the Rabi splitting and CIT linewidth.
By placing the probe atom inside an atomic mirror or outside the cavity,
non-Hermitian cavity-atom couplings give rise to tunable resonance shifts.
Our work provides a way to detect and control light-matter
interaction in atomic cavities.

\begin{acknowledgments}
This work is supported by the National Natural Science Foundation of China under Grants No. 92476115 and No. 12674448.
\end{acknowledgments}

\appendix

\section{Exact spatial selection rule for the dark cavity supermode}
\label{app:spatial_selection_rule}

The waveguide-mediated couplings between the probe atom and the four
cavity atoms in Eq.~\eqref{eq:Heff_real_space} form a vector in the
single-excitation subspace,
\begin{equation}
    \ket{v_p}=-i\GAC\sum_{i=1}^{4}
    e^{ik_0|x_p-x_i|}\ket{\tilde e_i}.
\label{eq:app_probe_coupling_vector}
\end{equation}
The reverse coupling is described by the row vector
$\bra{v_p^*}=(\ket{v_p})^T$, where the transpose is taken in the
atomic excitation basis.
At $W=2\Gamma_A$, the dark cavity supermode is
\begin{equation}
    \ket{A_-}=\frac{\ket{\tilde e_2}-\ket{\tilde e_3}}{\sqrt{2}}.
\label{eq:app_dark_mode}
\end{equation}
Its left eigenvector satisfies $\bra{A_-^L}=\bra{A_-}$.
For an arbitrary probe position, the couplings are
\begin{align}
    g_{A-,L}^{r}(x_p)&=\braket{A_-^L}{v_p}\nonumber\\
    &=-\frac{i\GAC}{\sqrt{2}}
    \label{eq:app_dark_mode_coupling_L}
    \left[e^{ik_0|x_p-x_2|}-e^{ik_0|x_p-x_3|}\right],\\
    g_{A-,R}^{r}(x_p)&=\braket{v_p^*}{A_-}\nonumber\\
    &=-\frac{i\GAC}{\sqrt{2}}
    \left[e^{ik_0|x_p-x_2|}-e^{ik_0|x_p-x_3|}\right].
    \label{eq:app_dark_mode_coupling_R}
\end{align}

For $x_p\le x_2$ or $x_p\ge x_3$, the propagation distances to the
two inner atoms differ by $x_3-x_2=\lambda_0$. Their phase factors
are therefore equal, giving $g_{A-,L}^{r}=g_{A-,R}^{r}=0$.
The probe atom thus decouples from
the dark cavity supermode when placed inside the atomic mirror or outside the
cavity.

When the probe atom is placed inside the cavity ($x_2<x_p<x_3$), the couplings follow from
Eqs.~\eqref{eq:coupling_vectors_start}--\eqref{eq:coupling_vectors}
in Sec.~\ref{sec:formalism}.
With Eqs.~\eqref{eq:app_dark_mode_coupling_L} and~\eqref{eq:app_dark_mode_coupling_R},
the spatial dependence of $g_{A-}^{r}$ is
\begin{equation}
 g_{A-}^{r}(x_p)=
 \begin{cases}
 0, & x_p\le x_2,\\[2pt]
 g_0\,\sin(k_0d_a),
     & x_2<x_p<x_3,\\[2pt]
 0, & x_p\ge x_3.
 \end{cases}
\label{eq:app_dark_mode_selection_rule}
\end{equation}
This equation covers the probe atom's coupling to the dark cavity supermode,
as discussed in Secs.~\ref{sec:spatial_mode_selection},~\ref{sec:probe_inside_left_mirror},
and~\ref{sec:probe_outside_cavity}.

\section{Width of the position-dependent transparency window}
\label{app:cit_position_width}

We consider $W=2\Gamma_A$ and a probe inside the cavity with
$\dw=\Gamma_f=0$. Equation~\eqref{eq:S12_G33} gives the transmission probability
\begin{equation}
    |S_{12}|^2=
    \frac{|\Delta^2+i\Gamma_A^p\Delta-\Delta\Sigma_{\mathrm{fb}}|^2}
    {|\Delta^2+i(\Gamma_A^p+\Gamma_B^p)\Delta
    -\Delta\Sigma_{\mathrm{fb}}|^2}.
\label{eq:app_cit_exact_transmission}
\end{equation}
Using $(g_{A-}^{\mathrm{cav}})^2=g_0^2\sin^2\phi$ from
Eqs.~\eqref{eq:coupling_vectors_start}--\eqref{eq:coupling_vectors},
the self-energies in Eqs.~\eqref{eq:SigmaA_schur}
and~\eqref{eq:SigmaS_schur} give, for $|\Delta|\ll\Gamma_A$,
\begin{equation}
    \Delta\Sigma_{\mathrm{fb}}=
    (g_{A-}^{\mathrm{cav}})^2+i\Gamma_A^p\Delta
    +O\!\left(\frac{\Gamma_A^p\Delta^2}{\Gamma_A}\right).
\label{eq:app_cit_feedback_expansion}
\end{equation}
When $\Gamma_B^p \gg |g_{A-}^{\mathrm{cav}}|$, substituting into Eq.~\eqref{eq:app_cit_exact_transmission} gives
\begin{equation}
    |S_{12}(\Delta)|^2\simeq
    \frac{(g_{A-}^{\mathrm{cav}})^4}{(g_{A-}^{\mathrm{cav}})^4+(\Gamma_B^p)^2\Delta^2}.
\label{eq:app_cit_lorentzian}
\end{equation}
This unit-height peak has half-maximum $|S_{12}(\Delta)|^2 = 0.5$ at
$\Delta_\pm\simeq\pm (g_{A-}^{\mathrm{cav}})^2/\Gamma_B^p$.
Their separation gives the FWHM at $W=2\Gamma_A$.
Similarly, using $(g_{S+}^{\mathrm{cav}})^2=g_0^2\cos^2\phi$ for
$W=-2\Gamma_A$ gives the other case of Eq.~\eqref{eq:cit_position_width},
\begin{equation}
    \operatorname{FWHM}\simeq
    \frac{2g_0^2}{\Gamma_B^p}
    \begin{cases}
        \sin^2\phi, & W=2\Gamma_A,\\
        \cos^2\phi, & W=-2\Gamma_A.
    \end{cases}
\label{eq:app_cit_position_width}
\end{equation}
Each window disappears when the corresponding dark-mode coupling vanishes.
For the parameters in Fig.~\ref{fig:probe_position_heatmaps}(d), these
approximate widths agree well with the numerical results.

\bibliography{ref_jiashu}
\end{document}